\documentclass[11pt]{article}
\usepackage{amsmath,amsfonts,amssymb,amsthm,mathtools,algorithm2e} 
\usepackage{geometry}
\usepackage{color}
\usepackage{soul}
\usepackage{booktabs}
\usepackage{float}
\usepackage{comment}
\usepackage{hyperref}
\hypersetup{hidelinks}

\DeclareMathOperator*{\argmin}{arg\,min}
\DeclareMathOperator*{\argmax}{arg\,max}

\title{Stress Field Reconstruction and Optimal Sensor Placement for Sparse EDXRD Measurements}
\author{Adeline Wihardja, Carter Cocke, Kaushik Bhattacharya}
\date{December 2026}

\begin{document}

\maketitle
\begin{abstract}
    Energy-dispersive X-ray diffraction (EDXRD) provides measurements of elastic strain which, when combined with total deformation measurements, enable the determination of plastic strain. However, these measurements are sparse due to practical experimental limitations. In this paper, we formulate full-field stress reconstruction from sparse EDXRD data as a physics-constrained Bayesian inverse problem, where the reconstructed stress field satisfies known physics: mechanical equilibrium, and prescribed boundary and loading conditions. We further use the result to inform optimal experimental design that sequentially selects measurement locations to reduce uncertainty in the reconstructed stress field. We use synthetic elastoplastic data to demonstrate that our method reconstructs mechanically admissible stress fields from sparse measurements and that optimized sensor placement improves reconstruction accuracy.
\end{abstract}

\section{Introduction}
The design of the next generation of structural materials requires an understanding of their complex behavior. Materials such as additively manufactured metals and lattice materials are important for applications in energy absorption, impact-mitigating structures, and aerospace and automotive industries (e.g., \cite{Chen2026Advances}). These materials often exhibit history, rate, and temperature-dependence, and are nominally anisotropic with complex plastic behavior. Their usefulness in engineering design depends on the availability of accurate constitutive models that can predict their response for complex real engineering applications. Such constitutive relations serve to connect the internal state of the material to measurable quantities (viz., strain and stress). For simple or established material classes, decades of theory and experimental studies often provide a clear physics-based form of these material models. However, for most history-dependent materials (e.g., elastoplastic materials), the governing physics involving plasticity are still not fully understood. Currently, there are many different plasticity models \cite{Cazacu2020Plasticity}, but calibrating and validating these models remains a challenge. It is of interest to learn plastic behavior directly from experimental measurements in complex geometries, leveraging access to complex states of the material to better inform the development of an appropriate model through a reduced number of experiments.

Learning plasticity directly from experiments requires access to the internal fields that govern the material history. Traditional characterization often relies on global force and displacement measurements in an experiment. However, both the global measurements and global, nominal stresses and strains give limited information about the plastic strain fields and their evolution that arise near stress concentrations, defects, or localizations. Current advances in optics and electronics address parts of this limitation by enabling access to full-field deformation measurement. Digital image correlation (DIC) now provides full-field total strain measurements on specimen surfaces \cite{sutton2009image,hild2006digital,sutton1983determination}. However, since DIC only measures the total strain field, it does not provide enough information to learn the behavior of history-dependent materials. In history-dependent solids, the stress depends not only on the total strain, but also on internal or state variables representing the history. In particular, in elastoplastic solids, the response depends on the plastic strain. 

To fully understand plastic behavior, one needs to supplement the DIC measurements with access to the internal variable beyond total strain. X-ray diffraction-based measurements can provide this additional information since they can measure changes in lattice spacing non-destructively, and thus give access to the elastic lattice strain in crystalline materials \cite{noyan1987residual,
harding1990energy,kampfe2005energy,pokharel2015insitu}.  In this work, we focus on energy-dispersive X-ray diffraction (EDXRD), which uses a polychromatic beam and a detector at a fixed scattering angle \cite{harding1990energy, kampfe2005energy}. In EDXRD, the measured lattice strains are averaged over a collection of grains \cite{withers2001residual}, and thus provide macroscopic elastic strain measurements \cite{park2022new}. Coupled with total strain measurements from DIC, EDXRD provides access to plastic deformation fields.  EDXRD has also been used to measure the elastic strain profile to understand local phenomena such as fatigue cracks \cite{croft2002strain,croft2005strain}. Recently, laboratory-based EDXRD has been developed to learn plastic behavior during in situ loading of additively manufactured Ti-6Al-4V with complex specimen geometries \cite{amirlaboratory}.

A key difficulty, however, is that EDXRD measurements are sparse. Each EDXRD measurement point corresponds to a finite gauge volume and needs some acquisition time to achieve adequate counting statistics that capture the diffraction peaks sufficiently accurately \cite{harding1990energy}. Thus, typically, one takes a sequence of pointwise measurements in the region of interest and assembles them. One can take as many measurement points as desired in principle; however, there are practical limitations. First, each EDXRD measurement is costly in terms of  beam time. Second, the specimen needs to be held at a prescribed load while the diffraction scan is performed. The specimen may undergo creep and stress relaxation during the measurement, which means data at different locations do not reflect the same stress state. These difficulties lead to sparse measurements, and the full-field mechanical stress state must then be inferred from these sparse data.

This leads to an inference problem to obtain the unknown full-field stress, given sparse data points of elastic strain from EDXRD. Direct interpolation between data points has often been used to obtain a full spatial map \cite{amirlaboratory}, but the resultant full-field stress may not satisfy the physics of the problem, which must be satisfied regardless of the constitutive law. This inference should not be done independently of the physics of the problem; knowledge from measurements must be supplemented with additional physics knowledge. The stress field should be mechanically admissible, i.e., satisfy equilibrium in the body and traction-free boundary conditions, as well as known resultant loads on the loading boundaries (a similar construction to this has been used in the context of 3D X-ray diffraction experiments \cite{cockeRecoveringIntragranularStrain2025,cockePhysicsawareGlobalRietveld2026}). It is important to note that because the number of field unknowns is much larger than the number of EDXRD measurements, the reconstruction is an underdetermined inverse problem and must be regularized by prior mechanical information. A Bayesian inverse problem formulation provides such a regularization and serves as a natural setting to consider this problem.

In this work, we formulate the inference of stress fields from sparse EDXRD measurements as a Bayesian inverse problem \cite{stuart2010inverse, dashti2013bayesian}. Bayesian inverse methods have been used in various fields to use data to more accurately inform physics-based models. Examples include fluid mechanics \cite{cotter2009bayesian}, groundwater flow \cite{woodbury2000full}, seismic \cite{bui2013computational}, and thermoacoustic \cite{juniper2022generating} problems, and the discovery of constitutive laws in solid mechanics \cite{vigliotti2018bayesian,joshi2022bayesian}. In the current setting, the unknown stress field is constrained to satisfy the physics of the problem, i.e., equilibrium and the prescribed boundary and loading conditions. The EDXRD measurements are treated as noisy observations of particular stress components at sparse locations. The Bayesian formulation naturally combines sparse measurements with prior information, and the result of Bayes' rule is the posterior of the stress field given the data and prior beliefs. Due to the nature of our problem, this inference is underdetermined, and hence extremely ill-posed. For an underdetermined inverse problem, there exist multiple solutions that can explain all the data collected. Thus, the choice of prior is critical to fill in the missing information on parts that have no data measurements, and the resulting field is highly sensitive to this choice \cite{stuart2010inverse}. Under Gaussian assumptions and linearity, the mean stress field and a posterior covariance can be obtained. The posterior mean corresponds to the maximum a posteriori (MAP) estimate and thus is the most likely stress field. The posterior covariance reflects uncertainties in the stress field caused by measurement noise, limited sampling, and prior beliefs. 

A Bayesian formulation also provides a path for uncertainty quantification; this can further be used to guide the experiments. Since EDXRD measurements are expensive and long scan times introduce unwanted creep during experiments, determining the location of each measurement is critical. An informative measurement reduces the uncertainty in the resulting inferred stress fields, while a non-informative one provides redundant information. We therefore use the idea of sequential reconstruction  where we add measurement points one by one, choosing each point to reduce the updated uncertainty.  Specifically, we maximize the expected information gain, which, under our assumptions of a Gaussian prior, Gaussian noise, and a linear forward model, is equivalent to minimizing the determinant of the posterior covariance.    This is also known as the D-optimal criterion \cite{kiefer1960equivalence}.  In summary, in this work, we aim to address both the inverse problem of stress reconstruction and the experimental design problem of selecting the optimal measurement locations that are most informative to learn plasticity behavior.

The remainder of this paper is organized as follows. We first formulate the admissible stress inference problem and its Bayesian perspective in Section~\ref{sec:formulation_abc}.  Specifically, we describe the problem in Section~\ref{sec:description}, describe the inverse problem in Section~\ref{sec:discreteformulation},  and the optimal placement in Section~\ref{sec:optimal_placement}. We demonstrate our approach in Section~\ref{sec:demo_abc} using synthetic elastoplastic data, generated with a variational J2 plasticity model given in Appendix~\ref{app:synthetic}.  We conduct an extensive parameter study.  We demonstrate the optimal sensor placement in Section~\ref{sec:sensor}.   We conclude in Section~\ref{sec:conc}.


\section{Formulation} \label{sec:formulation_abc}

\subsection{Problem description} \label{sec:description}

In an EDXRD experiment, a thin specimen is subjected to uniaxial stress with a given load, and  two normal elastic lattice strain components  $(\epsilon^\text{e}_{11},\epsilon^\text{e}_{22})$ are measured at $N$ points $\{x_i\}_{i=1}^N \subset \Omega$.  Assuming isotropy, and with a knowledge of the elastic moduli, these are converted to stress components $(\sigma_{11},\sigma_{22})$ at each point.  Thus, our experimental data consist of $2N$ measurements of stress.  Our goal is to obtain the entire stress field $\sigma: \Omega \subset {\mathbb R}^2 \to {\mathbb R}_\mathrm{sym}^{2\times 2}$ subject to the following constraints:
\begin{subequations}\label{eq:stress_conditions}
    \begin{align}
    \nabla \cdot \sigma & = 0 \quad \text{in} \ \Omega, \label{eq:stress_conditions_div_constraint}\\
    \sigma n & = 0 \quad \text{on} \ \partial_\mathrm{f} \Omega, \label{eq:stress_conditions_traction_free_constraint} \\
    \int_{\partial_\mathrm{t} \Omega} \sigma n \, \mathrm{d}S = -\int_{\partial_\mathrm{b} \Omega} \sigma n \, \mathrm{d}S & = \begin{pmatrix} 0 \\ F \end{pmatrix}, \label{eq:stress_conditions_force_constraint}\\
     \int_{\partial \Omega} x \times \sigma n \, \mathrm{d}S & = 0. \label{eq:stress_conditions_moment_constraint}
    \end{align}
\end{subequations}
where we assume a state of plane stress, $\Omega$ is the region occupied by the specimen, $\partial \Omega = \partial_\mathrm{f} \Omega \cup \partial_\mathrm{t} \Omega \cup \partial_\mathrm{b} \Omega$ where $\partial_\mathrm{f} \Omega$ is a traction-free lateral edge, and $\partial_\mathrm{t} \Omega$ and $\partial_\mathrm{b} \Omega$ are the top and bottom parallel edges on which the force is applied.

We discretize our domain $\Omega$ by a conforming quadrilateral mesh and approximate the stress by globally continuous piecewise-bilinear basis functions, where each mesh node carries three nodal stress unknowns, $\{ \sigma_{11}, \sigma_{22}, \sigma_{12} \}$.
We note that the constraints (\ref{eq:stress_conditions}) on the stress are all linear, and therefore may be written in the discrete setting as  
\begin{equation} \label{eq:constraint}
\hat C \sigma = \hat f
\end{equation}
where $\hat C \in \mathbb{R}^{N_c \times 3N_\mathrm{n}}$, $\hat f \in \mathbb{R}^{N_c}$, $N_\mathrm{e}$ is the number of elements, $N_\mathrm{n}$ is the number of nodes, $N_\mathrm{t}$ is the number of nodes on the traction-free lateral surface $\partial_\mathrm{f} \Omega$, and $N_c = (2N_\mathrm{e} + 2N_\mathrm{t} + 4)$ is the number of constraints.  We refer the reader to Appendix~\ref{app:stress} for details.

Thus, our goal is to find the discrete stress field $\sigma$ subject to the constraint~(\ref{eq:constraint}) from the sparse experimental measurements.  Note that this is a severely ill-posed inverse problem for two reasons.  First, the number of nodes where we seek to find the stress is much larger than the number of measurement points.  Second, at each measurement point, we only have two components of the stress.

\subsection{Stress field reconstruction} \label{sec:discreteformulation}

We adopt a Bayesian formulation to solve this ill-posed inverse problem \cite{stuart2010inverse}.   This  framework postulates that the fields are uncertain and thus drawn from some probability distributions, and that our observations are noisy.  Specifically, it assumes that we have some prior knowledge or belief about our stress field, and uses noisy observations to find the posterior knowledge of the stress field.  

Given a (discrete) stress field $\sigma \in {\mathbb R}^{3N_n}$, our observation operator is a linear map
$G:({\mathbb R}^{2 \times 2}_\text{sym})^{N_n} \to {\mathbb R}^{2N}$,

\begin{equation}
   G\sigma = \bigl(\sigma_{11}(x_1),\sigma_{22}(x_1),\ldots,\sigma_{11}(x_{N}),\sigma_{22}(x_{N})\bigr)^\top.
\end{equation}
We assume that our observations are noisy, and thus, the actual observations are 
\begin{equation}
    y = G \sigma + \eta,
\end{equation}
where $\eta$ is the noise.   Let $\pi_\text{prior}$ be the prior distribution of our stress field.  The Bayesian framework enables us to compute the posterior distribution   $\pi_\text{post}$.

If we were to ignore the constraint~(\ref{eq:constraint}) for now, and assume that our prior is a Gaussian with mean $\sigma_0$ and covariance $C_0$ ( $\pi_\text{prior} \sim \mathcal{N}(\sigma_0,C_0)$), and our noise is also Gaussian with mean 0 and covariance $\Gamma$, $\eta \sim \mathcal{N}(0,\Gamma)$, then according to Bayes' rule, the posterior
\begin{equation} \label{eq:optim0}
    \pi_\text{post}(\sigma) \propto \exp \bigg( -\frac{1}{2} \left|{\Gamma^{-1/2}}(y-G\sigma)\right|^2 - \frac{1}{2} \left| C_0^{-1/2}(\sigma- \sigma_0)\right|^2 \bigg).
\end{equation}
Since our observation operator $G$ is linear, it follows that the posterior is also Gaussian $\pi_\text{post} \sim \mathcal{N}(\sigma_\text{MAP},C_\text{post})$, with mean and covariance
\begin{align}
    \sigma_\text{MAP} & = \sigma_0 + C_0 G^\top(\Gamma + G C_0 G^{\top})^{-1}(y - G \sigma_0), \label{eq:postmean} \\
    C_\text{post} & = C_0 - C_0 G^\top(\Gamma + G C_0 G^{\top})^{-1}GC_0. \label{eq:postcov} 
\end{align}
In this work, we are interested in smooth stress fields, and incorporate this into the prior by taking 
\begin{equation} \label{eq:c0}
C_0 = \left( \frac{1}{p(x)} + \tau \Delta \right)^{-1}
\end{equation}
where $p(x)$ is a position-dependent uncertainty, $\tau$ is a small parameter and $\Delta$ is the (discrete) negative Laplace operator $-\nabla^2$.  This choice leads to a non-diagonal covariance. 

We have to  modify this to account for the constraint~(\ref{eq:constraint}).   Fortunately, our constraint is also linear, and there are multiple approaches to doing so.  The key idea is that a Gaussian distribution restricted to an affine subspace is also Gaussian subject to normalization.   Thus, the prior and posterior remain Gaussian, and~(\ref{eq:optim0}) remains true in the constrained subspace. Thus, the problem of finding the mean of the posterior distribution is the constrained minimization problem, 
\begin{align} \label{eq:obj}
    \sigma_{\text{MAP}} = \argmin_{\{\sigma \in {\mathbb R}^{3N_n}: \ \hat C \sigma = \hat f\}} \mathcal{O} 
\quad \text{where }   \mathcal{O} = |\Gamma^{-1/2}(y-G\sigma)|^2+  |C_0^{-1/2}(\sigma-\sigma_0)|^2.
\end{align}
Further, since we know that our posterior is Gaussian, we can obtain the covariance as the inverse of the Hessian of the objective $\mathcal O$ at $\sigma_{\text{MAP}}$.

There are various approaches to solving the optimization problem~(\ref{eq:obj}).  We do so by parametrizing the constraint set and  turning the constrained problem into an unconstrained one in fewer variables. We write our general solution of the unknown stress field as
\begin{equation}
\sigma = \bar{\sigma} + Fz,
\end{equation}
where $r = \operatorname{rank} \hat{C}$, the columns of $F\in\mathbb{R}^{3N_n\times (3N_n-r)}$ span $\ker(\hat C)$, $z \in \mathbb{R}^{3N_n-r}$, and $\bar{\sigma} \in \operatorname{coim}(\hat{C})$. In this work, we obtain $\bar{\sigma}$ as the minimum-norm pseudoinverse solution of the constraint equality $\hat{C}\bar{\sigma} = \hat{f}$. We obtain this by projecting a zero-field to the coimage of the constraint matrix $\hat{C}$.  We use the singular value decomposition (SVD) of the constraint matrix $\hat{C}$ to form $F$ and $\bar{\sigma}$.

Given that $\bar{\sigma} \in \operatorname{coim}(\hat{C})$, we now seek to minimize the objective over $\ker(\hat C)$. Since $F$ is a lifting operator from $\ker(\hat C)$ to the full space of $\sigma$, we may rewrite~(\ref{eq:obj}) as an unconstrained optimization in $z$, \begin{equation}
    \min_{z} \mathcal O (\bar \sigma + Fz).
\end{equation}
We obtain the solution $z_\text{opt}$  by setting $\partial \mathcal{O} / \partial z = 0$, or
\begin{equation} \label{eq:solveNS}
    (F^\top G^\top \Gamma^{-1}GF+F^\top C_0^{-1}F) z_\text{opt} = -F^\top G^\top \Gamma^{-1}\tilde b - F^\top C_0^{-1}\tilde x_0,
\end{equation}
where $\tilde b = G \bar\sigma-y$, $\tilde x_0=\bar\sigma-\sigma_0$.  We obtain
\begin{equation} \label{eq:smap}
\sigma_\text{MAP} = \bar{\sigma} + F (F^\top G^\top \Gamma^{-1}GF+F^\top C_0^{-1}F)^{-1} (-F^\top G^\top \Gamma^{-1}\tilde b - F^\top C_0^{-1}\tilde x_0).
\end{equation}
Further, we can compute the inverse of the Hessian of the objective at $z_\text{opt}$, as
\begin{equation}\label{eq:cpostred}
    c_\text{post} = (F^\top G^\top \Gamma^{-1} G F+F^\top C_0^{-1}F)^{-1} \in \mathbb{R}^{(3N_n-r) \times (3N_n-r)}.
\end{equation}
Mapping this back to the full space, we obtain
\begin{equation} \label{eq:cpost}
    C_\text{post} = F(F^\top G^\top \Gamma^{-1} G F+F^\top C_0^{-1}F)^{-1}F^\top \in \mathbb{R}^{3N_n \times 3N_n },
\end{equation}
and this describes the uncertainty in the recovered stress field, $\sigma_\text{MAP}$.


\subsection{Optimal observation points}\label{sec:optimal_placement}
We now address the experimental design problem of optimally choosing the observation points to minimize the uncertainty in the recovered stress field.  To do so, we write $G=G(x), \ x = \{x_i\}_{i=1}^N, \ x_i \in \Omega$ to make the dependence of the observation operator $G$ on the observation positions explicit.   Our design variable is $x$, and our goal is to pick $x$ to maximize the amount of information that can be obtained from the new observations.  This is characterized by the {\it expected information gain} (EIG), which is defined as the expected Kullback--Leibler divergence from the prior distribution to the posterior distribution.  Since we have assumed a Gaussian prior and noise, and our observation operator is linear, the Bayesian framework \cite{lindley,chaloner1995bayesian} states that the expected information gain is given by 
\begin{equation} \label{eq:eig}
{\mathcal O}_\mathrm{EIG}(x) = \frac{1}{2} \log \left(\frac{\det c_0}{\det c_\text{post}(x)} \right),
\end{equation}
where $c_0$ is the current prior covariance in the reduced coordinates, and where $c_\text{post}(x)$ is given by~(\ref{eq:cpostred}) with $G=G(x)$. We pick the experimental points to maximize this expected information gain ${\mathcal O}_\mathrm{EIG}$.  Since the prior covariance $c_0$ is independent of $x$, this is equivalent to minimizing the determinant of the posterior covariance $c_\text{post}$ that describes the uncertainty.    Crucially, this does not depend on the experimental observation, and thus one can pick the observation points $x$ without iterating with the experiments.  It is possible to solve this by gradient-based optimization since we have an explicit expression~(\ref{eq:cpostred}) for $c_\text{post}$.   However, this is computationally demanding since we seek to use this method for complex domains, and thus have to resolve the domain with a large number of nodes $N_n$.  

Therefore, we limit $x$ to be chosen from a prescribed grid $X$ of points, and iteratively add a single observation point at a time.  Let us assume that we have made observations at $j$ points $\{x_1, \dots, x_j\}$, and have obtained the posterior covariance $c_\text{post}^j$.  We seek to find the next observation point $x$.  We set the prior covariance $c_0$ to $c_\text{post}^j$, and evaluate  $c_\text{post}(x)$ and ${\mathcal O}_\mathrm{EIG}(x)$ at each of the remaining points $x\in X \setminus \{x_1, \dots, x_j\}$ in the prescribed grid of points (i.e., by setting $G(x) \sigma = (\sigma_{11}(x), \sigma_{22}(x))^\top$), choosing the $x$ that maximizes~\eqref{eq:eig}.  We then make a measurement at that point and update the MAP stress and the covariance.  We initiate this procedure using a prior with mean $\sigma_0$ and covariance $c_0$.  The algorithm is shown in Algorithm~\ref{alg:alg}.

\begin{algorithm}
\caption{Iterative approach to optimal stress reconstruction and observation points \label{alg:alg}}
\textbf{Input:} Reference meshed domain $\Omega$, grid $X = \{x^p\}_{p=1}^P$ of potential observation points, maximum number of observations $N$, prior stress distribution $\sigma_0, C_0$, noise covariance $\Gamma$, applied load $F$\\
\textbf{Output:} Observation points $\{\bar x_n\}_{n=1}^N$, and a posterior stress distribution $\sigma_\text{MAP}, C_\text{post}$  \\
Compute  $\hat C$, $F$;\\
\While{$j \le N$,}{ 
\vspace{1mm}
$c_0 \gets c_\text{post}$;\\
\vspace{1mm}
\While{$k \le P$ and $x^k \notin \{\bar{x}^1, \dots, \bar{x}^{j-1}\} $}{
$G \gets G(x^k)$;\\
Compute $c^k = c_\text{post}(x^k)$ from~(\ref{eq:cpostred});\\
Compute $\mathcal{O}^k = \mathcal{O}_\mathrm{EIG}(x^k)$ from~(\ref{eq:eig});\\
}
$\bar{k} \gets \argmax_k \ \mathcal{O}^k$;\\
$\bar{x}^j \gets x^{\bar k}$;  $c_\text{post} \gets c^{\bar k}$;\\
}
Obtain $y$ from an observation at $\bar{x}^j$;\\
Compute $\sigma_\mathrm{MAP}$ from~(\ref{eq:smap});
\end{algorithm}


\section{Stress recovery using synthetic data} \label{sec:demo_abc}

We now validate our method using synthetic data, and conduct a parameter study.  In this section, we focus on stress recovery and assume that the data are collected at a fixed set of points.    We defer the experimental design problem of selecting the observation points until the next section.  

\subsection{Data generation and typical result}

\begin{figure}
    \centering
    \includegraphics[width=0.7\linewidth]{ 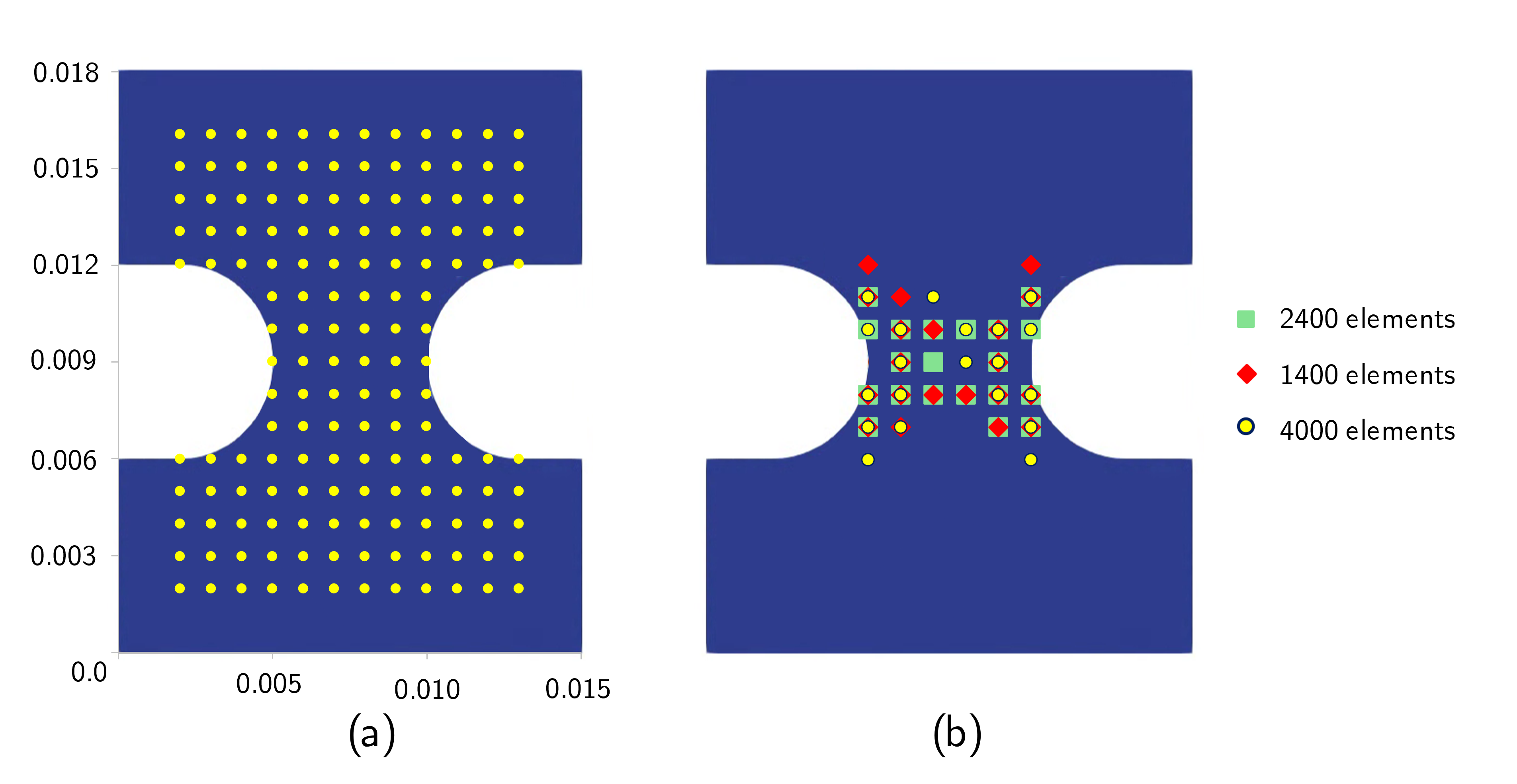}
    \caption{(a) Model specimen for the inference problem and the chosen initial grid of possible measurement placements. (b) Optimal sensor placements with 20 sensors for various mesh refinements.}
    \label{fig:grid}
\end{figure}

\begin{table} 
    \centering
    \caption{Constitutive parameters used for synthetic data studies (with $\mu$ the shear modulus determined from $E$ and $\nu$).}
    \label{table:copper_plasticity_parameters}
    \begin{tabular}{l l l l l l l l l}
      \toprule
       & $E$ [GPa] & $\nu$ & $n$ & $m$ & $\epsilon^\mathrm{p}_0$ & $\dot{\epsilon}_0^\mathrm{p}$ [s$^{-1}$] & $\sigma_y$ [Pa] & $F$ [N] \\
      \midrule
      Copper & 100 & 0.33 & 3.23 & 3.0 & $2 \times 10^{-2}$ & $1 \times 10^4$ & $0.002\times\mu$ & 600 \\
      \bottomrule
    \end{tabular}
\end{table}

\begin{figure}
    \centering
    \includegraphics[width=1.0\linewidth]{ 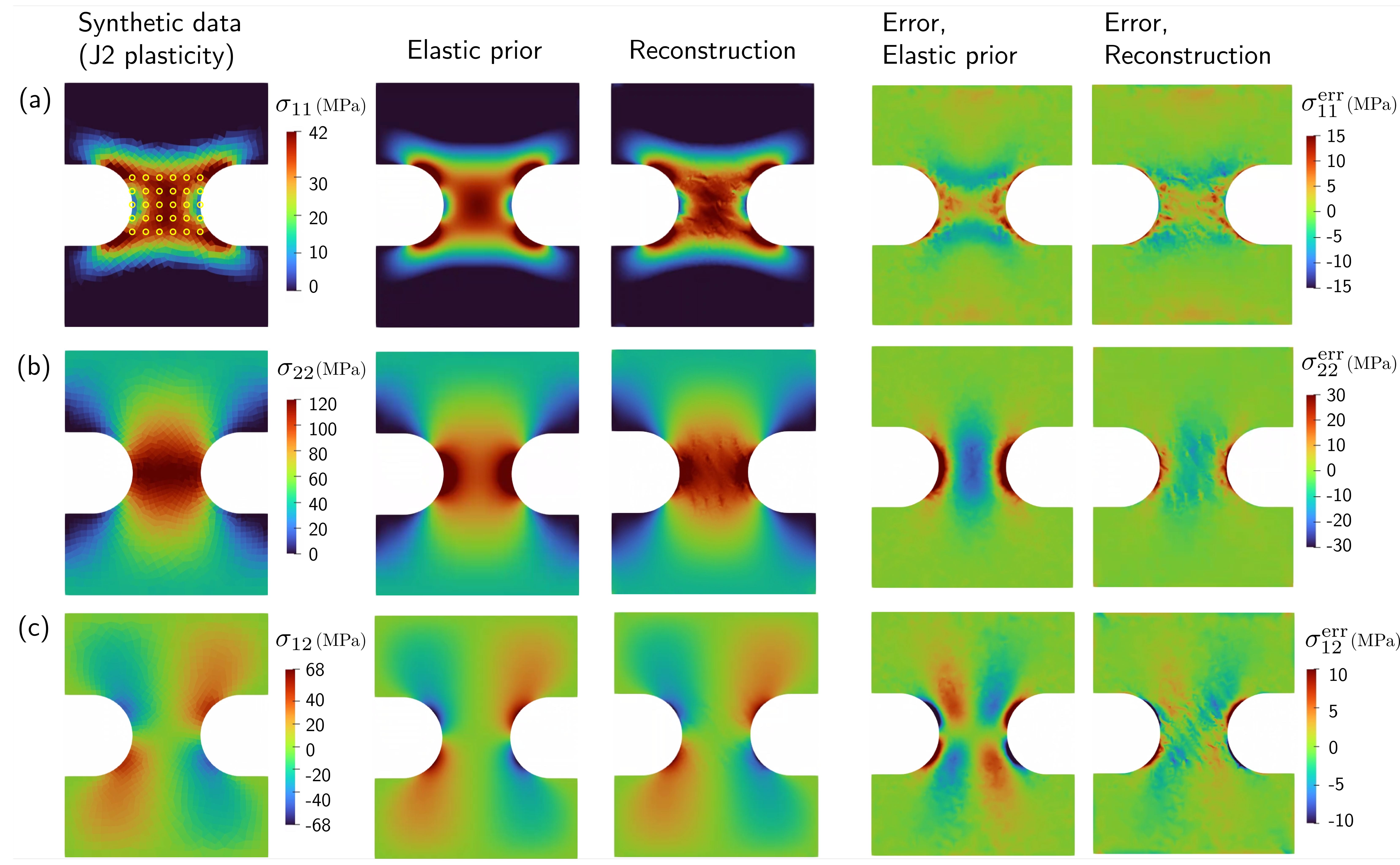}
    \caption{From left to right: synthetic stress field (J2 plasticity) with the 30 measurement points, elastic prior, reconstructed stress $\sigma_\text{MAP}$, error in elastic prior, and error in the recovered stress $\sigma^\text{err}$ for: (a) $\sigma_{11}$, (b) $\sigma_{22}$, and (c) $\sigma_{12}$.}
    \label{fig:res}
\end{figure}

We assume a copper specimen governed by J2 plasticity with isotropic hardening (see Appendix~\ref{app:synthetic} for details), and material parameters given in Table~\ref{table:copper_plasticity_parameters}. The specimen has $0.015$\,m $\times$ $0.018$\,m $\times$ $0.001$\,m dimensions, and is loaded by a $600$\,N force applied as a uniform traction on the top and bottom.  We solve the problem using a finite element method implemented in the \texttt{deal.II} library \cite{dealII94} using a three-dimensional mesh of hexahedral elements to obtain the ``true'' stress field. We then obtain the data by sampling it at 30 points (on the mid-plane through the specimen thickness), as seen in Figure~\ref{fig:res} (left). Every measurement is corrupted with independent Gaussian noise, $\eta \sim \mathcal{N}(0, \gamma^2)$, so that the assumed noise in the inversion framework matches the noise we sampled.  

We then use the approach described above to obtain the inferred stress field $\sigma_\text{MAP}$.  We take $\Gamma = \operatorname{diag}(\gamma(x_i)^2)$ for the data points in the left panel of Figure~\ref{fig:res}(a). Here, $\gamma(x_i) = 10$\,MPa, for both components and all sensors. This reflects a typical value from EDXRD measurements, where a typical strain uncertainty is $\epsilon = 0.01\%$, with $E = 100$\,GPa in copper \cite{amirlaboratory}. We pick our prior to be the elasticity solution under the same material properties $(E,\nu)$ in Table~\ref{table:copper_plasticity_parameters} and the same loading of 600\,N and traction boundary condition, i.e.,  $\sigma_0 = \sigma_\text{elastic}$. This is considered under the assumption that in most cases only a small part of the specimen undergoes plastic deformation, with the rest remaining largely elastic. Another consideration is the numerical convenience and fast computation of an elastic solution.   We take  $\tau = 10^{-15}$ and $p(x) = (70\%\times \sigma_0^{VM}(x))^2$ in~(\ref{eq:c0}), which is scaled by the elastic von Mises stress $\sigma_0^{VM}$ to give approximately the correct order of stress magnitude. This choice of regularization in the covariance matrix allows us to recover a sufficiently smooth posterior stress field. The value of $\tau$ necessary for a sufficiently regular solution is problem-dependent. 

The results are shown in Figure~\ref{fig:res} where the synthetic data, prior and the stress reconstruction are all computed at a discretization of 2400 elements. To compare the prediction of the recovered stress field with the ground truth from full-field synthetic data (noise-free synthetic stress), we quantify the normalized $L_2$ error in all three stress components, i.e.,
\begin{equation} \label{eq:error}
    e_{11} = \frac{\| \sigma_{\mathrm{MAP},11} - \sigma_{11}\|_2}{\|\sigma_{11}\|_2}, \,e_{22} = \frac{\| \sigma_{\mathrm{MAP},22} - \sigma_{22}\|_2}{\|\sigma_{22}\|_2}, \, e_{12} = \frac{\| \sigma_{\mathrm{MAP},12} - \sigma_{12}\|_2}{\|\sigma_{12}\|_2},
\end{equation}
and tabulate our results in Table~\ref{table:sumerror}. We also compare the covariance reduction, i.e., the $L_1$ norm of the posterior covariance relative to the $L_1$ norm of the prior covariance. 
Note that due to the choice of prior covariance $C_0$ above, it varies with the choice of $\sigma_0,\tau$, and mesh resolution. Therefore, we report the reduction for meaningful comparison across the different parameter studies.

As seen in Figure~\ref{fig:res} and Table~\ref{table:sumerror}, the stress reconstruction using our framework reduces the error in all three components relative to the elastic prior. Overall, the $L_2$ error in all components is $7.1\%$ for the reconstructed case and $13\%$ for the elastic prior. Further, there is a $29\%$ reduction in the posterior covariance $L_1$ norm. At $600$\,N, the plastic zone is concentrated in the neck of the specimen, and the improvement is most significant in $\sigma_{22}$, where the deviation of the plastic solution from the elastic prior is the largest. We note that in an EDXRD measurement, the measurement noise is uniform, with $\gamma=10$\,MPa for both measured components, but $\sigma_{11}$ is much smaller in magnitude than $\sigma_{22}$ in our setting. The noise-to-signal ratio is thus much higher in $\sigma_{11}$ than in $\sigma_{22}$, with the plastic deviation in $\sigma_{11}$ being comparable to $\gamma$. This leads to $\sigma_{11}$ being insensitive to measurement data at low loads and thus, the $\sigma_{11}$ reconstruction does not significantly improve on the prior.

\begin{table}
\centering
\caption{Errors in the reconstructed stress field. The reference case uses 2400 elements, $\tau = 10^{-15}$, and $600$\,N load. All cases use the point measurements in the left panel of Figure~\ref{fig:res}(a) as data unless specified otherwise.}
\label{table:sumerror}
\begin{tabular}{lcccc}
\toprule
\textbf{Case} & $e_{11}$ & $e_{22}$ & $e_{12}$ & \text{Covariance reduction} \\
\midrule
Elastic prior (600\,N) & 0.10 & 0.13 & 0.14 \\
\addlinespace
\addlinespace
\multicolumn{5}{l}{\textbf{Load levels (Section~\ref{sec:loadlevels} and Fig.~\ref{fig:diffload})}}\\
500\,N & 0.05 & 0.04 & 0.08 &0.09\\
600\,N & 0.08 & 0.06 & 0.10 &0.71\\
700\,N & 0.15 & 0.07 & 0.11 &0.70\\
800\,N & 0.22 & 0.07 & 0.13 &0.70\\
\addlinespace
\multicolumn{5}{l}{\textbf{Mesh refinement (Section~\ref{sec:mesh} and Fig.~\ref{fig:meshstudy})}}\\
4000 elements & 0.08 & 0.08 & 0.10  &0.80 \\
2400 elements & 0.08 & 0.06 & 0.10 &0.71\\
1400 elements & 0.09 & 0.06 & 0.10 &0.70\\
\addlinespace
\multicolumn{5}{l}{\textbf{Choice of prior covariance (Section~\ref{sec:tau} and Fig.~\ref{fig:difftau})}}\\
$\tau = 10^{-18}$ & 0.10 & 0.11 & 0.14 &4.9\\
$\tau = 10^{-15}$ & 0.08 & 0.06 & 0.10 &0.71\\
$\tau = 10^{-12}$ & 0.10 & 0.12 & 0.15 &0.73\\
\addlinespace
\multicolumn{5}{l}{\textbf{Choice of prior (Section~\ref{sec:prior} and Fig.~\ref{fig:diffprior})}}\\
Elastic & 0.08 & 0.06 & 0.10 & 0.71 \\
Uniform, $100$\,Pa & 0.94 & 0.38 & 0.64 & 3.7\\
Uniform, $60$\,MPa & 1.68 & 0.32 & 1.11 &3.0\\
Uniform, $100$\,MPa & 2.15 & 0.38 & 1.54 &2.5\\
\addlinespace
\multicolumn{5}{l}{\textbf{Measurement points (Section~\ref{sec:diffmeas} and Fig.~\ref{fig:diffmeas})}}\\
Dist.~a, 50 points (Fig.~\ref{fig:diffmeas}a) & 0.09 & 0.08 & 0.12 &0.71\\
Dist.~b, 54 points (Fig.~\ref{fig:diffmeas}b) & 0.11 & 0.11 & 0.16 &0.80\\
Dist.~c, 90 points (Fig.~\ref{fig:diffmeas}c) & 0.10 & 0.06 & 0.10 &0.64\\
\addlinespace
Optimal, 20 points (Fig.~\ref{fig:optimal2compare}a) & 0.09 & 0.08 & 0.11  & 0.71\\
Manual, 20 points  (Fig.~\ref{fig:optimal2compare}b) & 0.09 & 0.11 & 0.14  & 0.76\\
\bottomrule
\end{tabular}
\end{table}

\subsection{Parameter study}
We now investigate the sensitivity of the reconstructed stress, $\sigma_\text{MAP}$, to the various physical and numerical parameters. Synthetic data are given in the left-most column of Figure~\ref{fig:res}, sampled from data points shown in the left panel of Figure~\ref{fig:res}(a). We assume an elastic prior and covariance as above; this can be seen in the second column of Figure~\ref{fig:res}. The geometry of the sample remains unchanged throughout, and unless otherwise specified, the body is subjected to a $600$\,N load and the mesh used is 2400 elements, with $\tau = 10^{-15}$.   All results are summarized in Table~\ref{table:sumerror}.

\subsubsection{Sensitivity of reconstructed stress to varying load levels} \label{sec:loadlevels}
\begin{figure}
    \centering
    \includegraphics[width=0.8\linewidth]{ 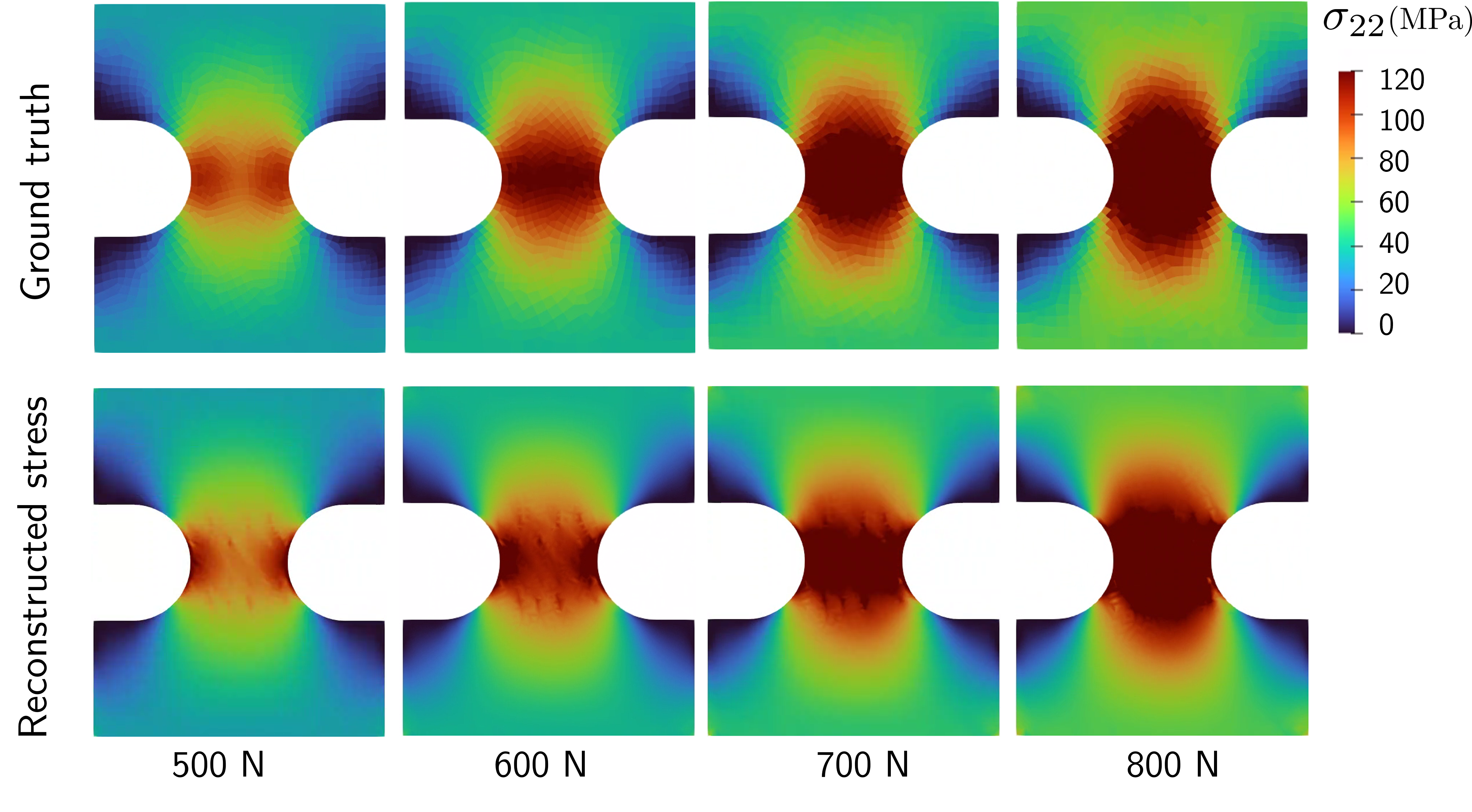}
    \caption{Sensitivity of reconstructed stress to varying load levels.  Comparison of the ground truth and the reconstructed axial stress $\sigma_{22}$ under loading with $F = 500$\,N, $F = 600$\,N, $F = 700$\,N, and $F = 800$\,N.}
    \label{fig:diffload}
\end{figure}

We perform stress field recovery and study the error in Equation~\eqref{eq:error} under $500$\,N, $600$\,N, $700$\,N, and $800$\,N.  The results are given in Table~\ref{table:sumerror} and shown in Figure~\ref{fig:diffload}.   We see a significant reduction in the error compared to the prior in the important stress component $\sigma_{\text{MAP},22}$, and a significant decrease (70\%) in the uncertainty or covariance, especially at the higher load levels.  The plasticity is significant at larger load levels giving rise to a deviation from the elastic prior.


\subsubsection{Sensitivity of reconstructed stress to mesh refinement} \label{sec:mesh}
\begin{figure}
    \centering
    \includegraphics[width=4.5in]{ 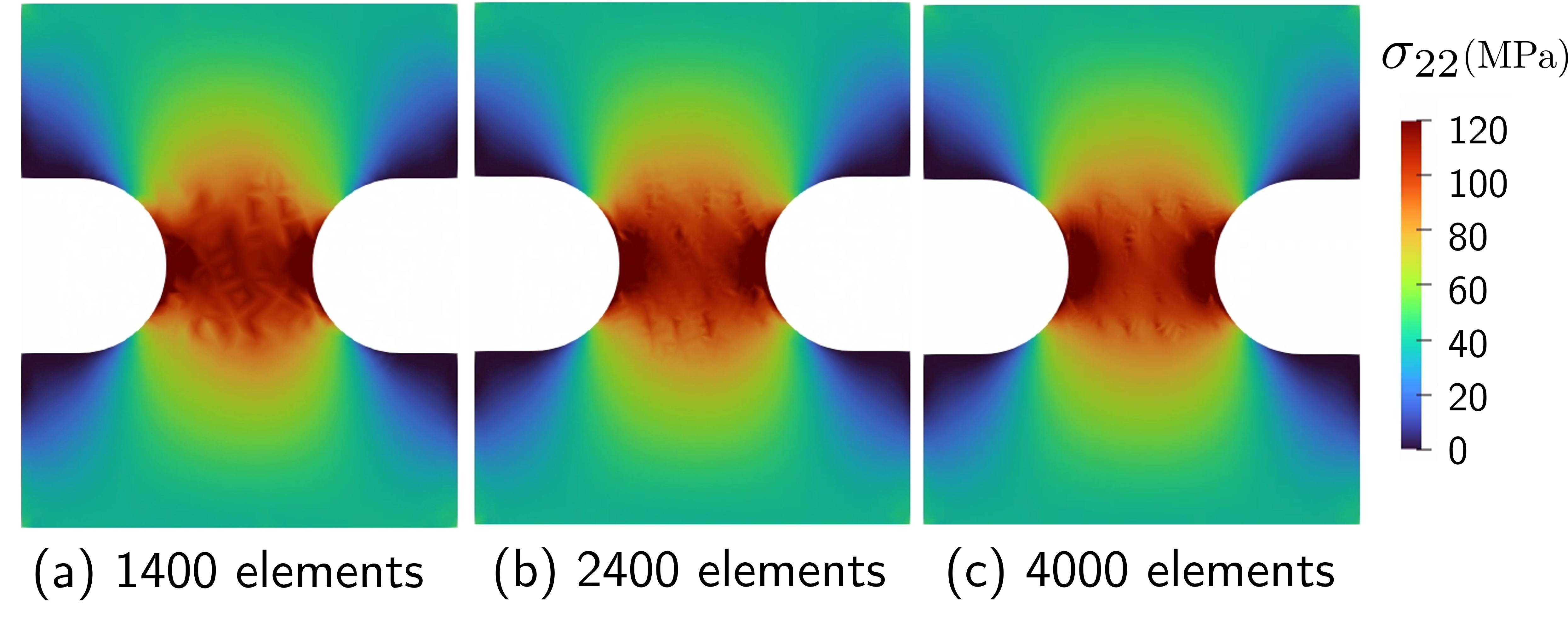}
    \caption{Sensitivity of reconstructed stress to mesh refinement.  
    Reconstructed stress field $\sigma_{\text{MAP},22}$ with 4000, 2400, and 1400 elements.}
    \label{fig:meshstudy}
\end{figure} 

We study the performance under various mesh refinements with 1400, 2400, and 4000 elements. The reconstructed stress field can be seen in Figure~\ref{fig:meshstudy}, and the errors are given in Table~\ref{table:sumerror}.  We do not see much difference in the overall error.  However, we observe from the figure that the mesh size affects the smoothness of the posterior stress field.  Recall that $\tau = 10^{-15}$ in all cases here.

\subsubsection{Sensitivity of reconstructed stress to prior covariance} \label{sec:tau}
\begin{figure}
    \centering
    \includegraphics[width=4.5in]{ 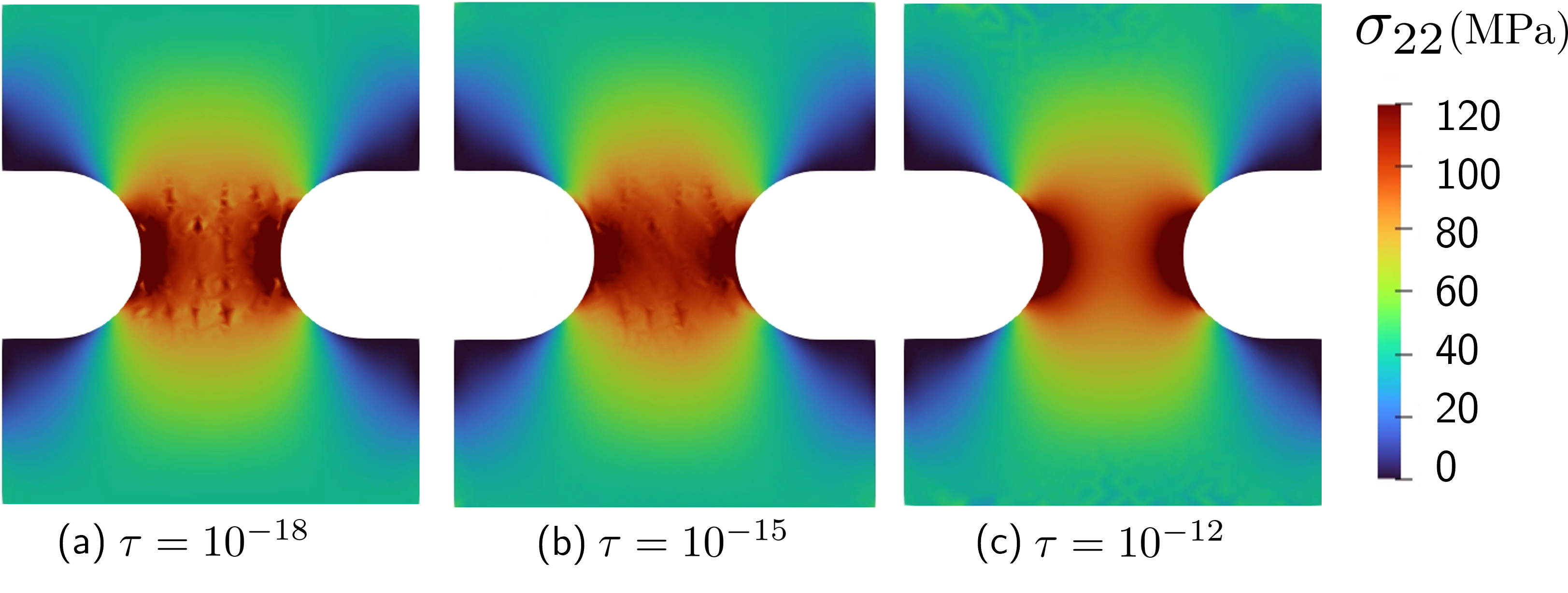}
    \caption{Sensitivity of reconstructed stress to  prior covariance.  Reconstructed stress field $\sigma_{\text{MAP},22}$ with  (a) $\tau = 10^{-18}$, (b) $\tau = 10^{-15}$, (c) $\tau = 10^{-12}$.}
    \label{fig:difftau}
\end{figure}

We study the performance for various choices of prior covariance, and in particular the regularization parameter $\tau$ (see Equation~(\ref{eq:c0})).  The results are shown in Figure~\ref{fig:difftau} and the errors in Table~\ref{table:sumerror}.   Focusing on the error in the axial component $\sigma_{22}$ in the table, we observe that the error is not monotone: we have high error for small and large values of $\tau$.  The reason is evident by examining the reconstructed stress in the figure.  With a small regularization parameter, $\tau = 10^{-18}$, we observe that the reconstructed field is extremely noisy with pronounced vertical streaks.  At large values, $\tau = 10^{-12}$, the field is extremely smooth.    However, recall that we impose equilibrium and the boundary conditions exactly, and our prior is a smooth elastic field that satisfies them.   Thus, the reconstruction favors the smooth prior over the data, which results in larger errors.  The intermediate value, $\tau = 10^{-15}$, strikes a balance between the two.  This emphasizes the need to choose the prior carefully.

\subsubsection{Sensitivity of reconstructed stress to various priors} \label{sec:prior}
\begin{figure}
    \centering
    \includegraphics[width=4.5in]{ 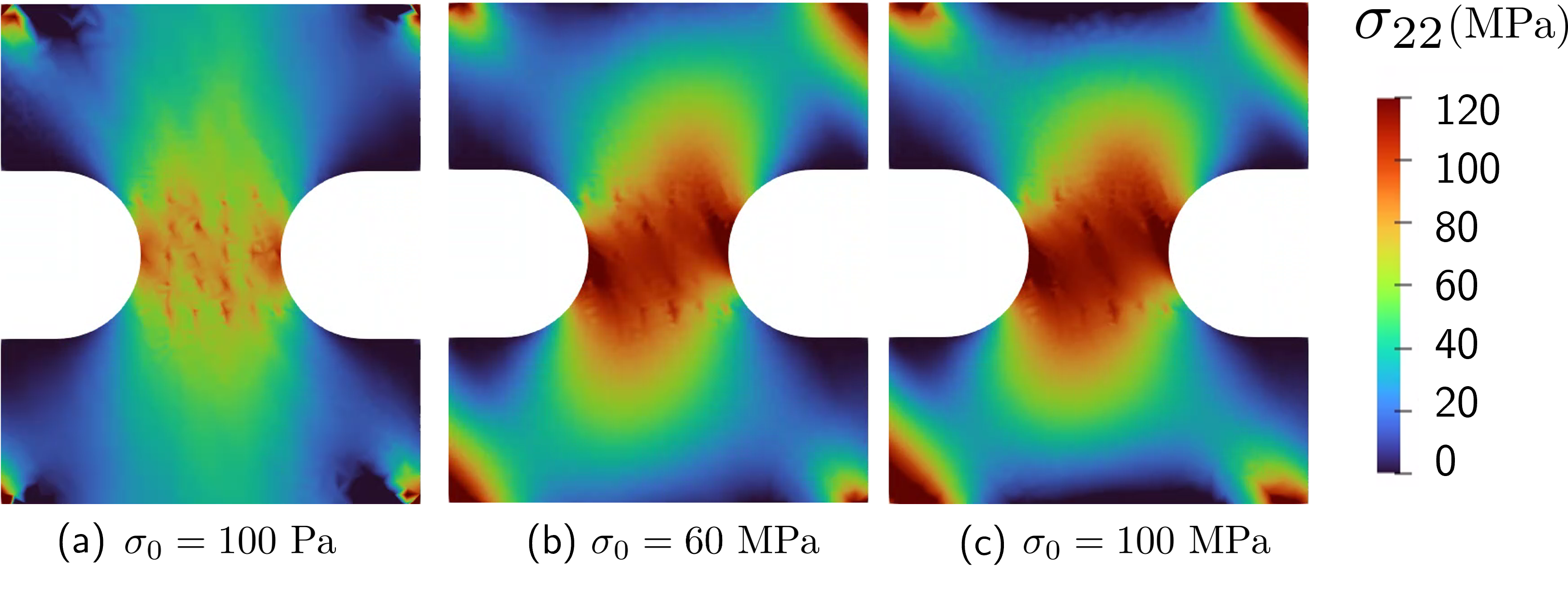}
    \caption{Sensitivity of reconstructed stress to various priors. Reconstructed stress $\sigma_{\text{MAP},22}$ under a uniform prior, (a) $\sigma_0=100$\,Pa, (b) $\sigma_0=60$\,MPa, (c) $\sigma_0=100$\,MPa.}
    \label{fig:diffprior}
\end{figure}

We continue the study of priors in Figure~\ref{fig:diffprior}, with the errors provided in Table~\ref{table:sumerror}.  We apply a uniform prior with various levels of axial stress.  We observe that the errors are extremely large in all components compared to the reconstruction with an elastic prior.  This is despite the fact that we impose equilibrium conditions exactly during the recovery.   This result shows that the chosen data points are insufficient to capture the physics of the problem without a proper choice of prior.
\subsubsection{Sensitivity of reconstructed stress to measurement points} \label{sec:diffmeas}

\begin{figure}
    \centering
    \includegraphics[width=4.5in]{ 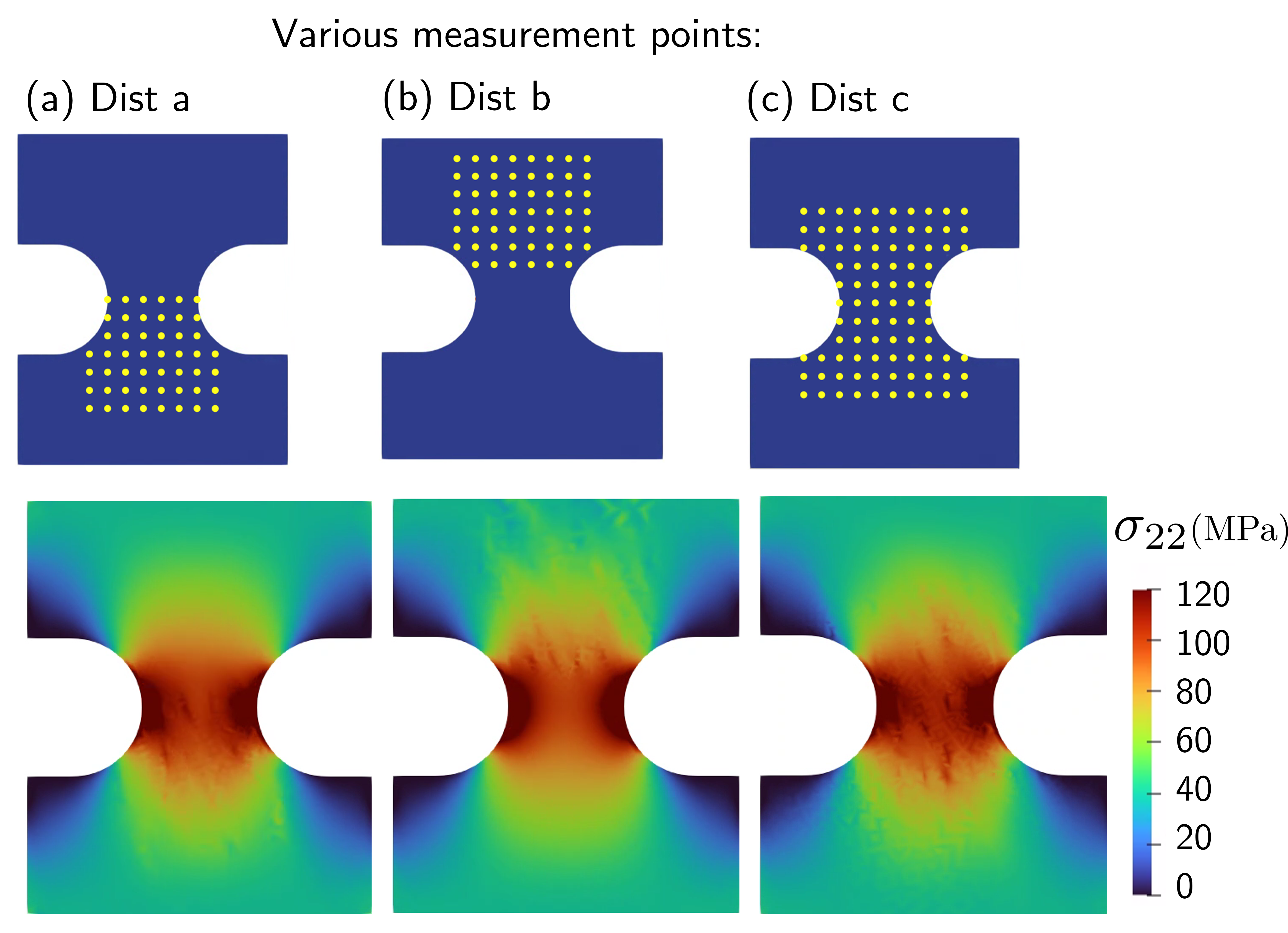}
    \caption{Reconstructed axial stress $\sigma_{\text{MAP},22}$ for three different measurement point patterns (shown in the top row).}
    \label{fig:diffmeas}
\end{figure}

We study the performance under various choices of measurement points. We study three different cases shown in Figure~\ref{fig:diffmeas} with the errors summarized in Table~\ref{table:sumerror}.  Unsurprisingly, the choice of measurement points significantly affects the resulting posterior stress field, with the smallest error occurring for the largest number of measurement points.


\section{Optimal choice of measurement points using synthetic data}  \label{sec:sensor}
\begin{figure}
    \centering
    \includegraphics[width=0.7\linewidth]{ 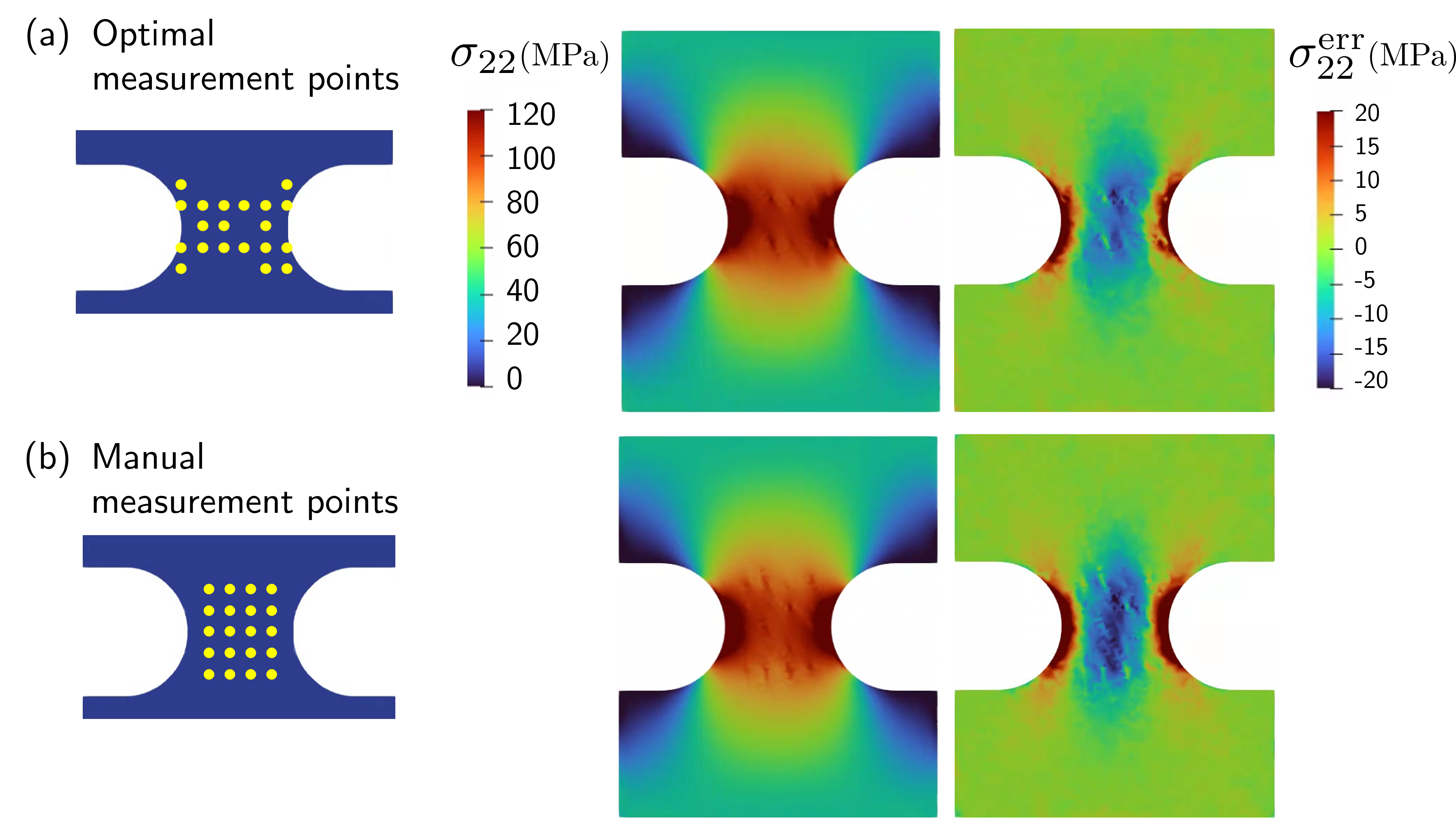}
    \caption{Reconstructed axial stress field $\sigma_{\text{MAP},22}$ and errors $\sigma_{\text{MAP},22}^\text{err}$ with 20 measurement points when (a) optimally placed and (b) manually placed.}
    \label{fig:optimal2compare}
\end{figure}

In the previous section, we observed that the accuracy of the stress recovery depends strongly on the number and placement of the measurements.  However, EDXRD is extremely expensive, and one would like to obtain the best possible recovery using a limited number of measurements.  This naturally leads us to explore the best choice of measurement points.  All other parameters are kept to be those of the base case in the previous study.

The problem under study is symmetric, and we could assume symmetry.  However, we choose not to do so because plastic deformation can eventually lead to shear bands with a loss of symmetry.  

We arbitrarily limit the number of measurement points to 20, which is fewer than in the previous studies.  We use the procedure described in Section~\ref{sec:optimal_placement} and Algorithm~\ref{alg:alg}.  The resulting choice of optimal points and  reconstructed stress field are shown in Figure~\ref{fig:optimal2compare} with the error and uncertainty reduction in Table~\ref{table:sumerror}.  We observe that the error and covariance reduction with 20 optimally placed points is comparable to that obtained with the 50 manually chosen points used earlier.  We also compare it with 20 manually chosen points, and this results in a larger error.  

It is also worthwhile to investigate the optimal sensor placement locations as the mesh is refined. Given our synthetic data and our choice of the prior, we found that mesh refinement does not significantly affect the optimal sensor placement locations, as shown in Figure~\ref{fig:grid}(b). This can be beneficial, since the cost of performing an SVD on the constraint matrix increases significantly with more degrees of freedom.

\section{Conclusions} \label{sec:conc}
In this paper, we present a physics-constrained Bayesian framework for reconstructing full-field stress from sparse EDXRD measurements.  The problem is severely ill-posed.  Therefore, we supplement the experimental observations with constraints (not penalties) on the allowable stress fields so that they are mechanically admissible, and regularize it with prior information by formulating it as a Bayesian inverse problem.  The Bayesian formulation also enables a method to optimally pick the measurement points.

We demonstrate and verify the method on an isotropic elastoplastic material using synthetic data.  We show that the method provides an accurate reconstruction of the stress field and a reduction of uncertainty.  However, it is sensitive to the prior and the choice of measurement points.  We expect the stress field to be smooth, and we incorporate this through the prior by adding a regularization or a Laplacian to the prior covariance.  The error depends on this regularization: too little regularization leads to a noisy reconstruction and large error, and too much regularization leads to an overly smooth reconstruction that underweights the data, again leading to large error.  Similarly, we expect the plastic region to be limited, and we incorporate this by using the solution to the elastic problem as a prior.  This performs significantly better than a uniform prior.  

Our results show that increasing the number of measurement points improves stress field recovery; however, each EDXRD measurement is expensive, so measurement points should be optimally selected to take as few measurements as possible while retaining accuracy.  We therefore propose a method to optimally select the measurement points by sequentially using the D-optimal experimental design criterion that maximizes the expected information gain; this is equivalent in our setting to the minimization of uncertainty measured as the determinant of the posterior covariance.  We show that 20 optimally chosen measurement points perform comparably to 50 manually chosen points, and better than 20 manually chosen points.

This work used synthetic data, and this provides access to the ground truth.  This is important to assess the level of regularization that one should use in the prior, or the nature of the prior.  However, the ground truth is not available in an actual experiment.  Regardless, we observe that the decrease of error correlates with the decrease of the posterior covariance, which is independent of the ground truth and available in an actual experiment.  Therefore, we can use the posterior covariance as a metric to guide the proper choice of prior.

We conclude with two potential routes for further exploration.  First, we note that the method is still computationally demanding since we need to perform an SVD on the constraint matrix.  The fact that the error and choice of measurement points are relatively insensitive to the mesh size in the range we studied suggests that we can use a coarse discretization for the choice of measurement points and use a fine discretization at the final step.

Second, EDXRD recovers the elastic strain, and requires additional measurement of the total strain using DIC to infer plastic strains.  The accuracy of the plastic strain thus depends on the accuracy of both the EDXRD and DIC measurements.  The accuracy of DIC depends on the choice of a grid and regularization (filter and subdomain size).   An understanding of how the choices in DIC and EDXRD affect the overall error is an important issue to be explored.

\section*{Acknowledgments}
We are grateful to Vikram Deshpande for suggesting this problem, and to Andrew Stuart and Angkur Shaikeea for useful discussions.  We gratefully acknowledge the financial support of the Office of Naval Research (through MURI award N00014-23-1-2654) and the MCE Center for AutoFab at Caltech.  CC is grateful for the support of the National Science Foundation through a graduate research fellowship (Award number 2139433).

\section*{Appendix}
\appendix 

\section{Discrete stress constraints} \label{app:stress}

Within each element, the stress field may then be written by interpolating the nodal values as
\begin{equation}
    \sigma_{ij}(x) = \sum_{n=1}^{N_{\mathrm{dof}}} \varphi_n(x)\sigma_{n,ij}.
\end{equation}
Any admissible stress field must satisfy Equation~\eqref{eq:stress_conditions}, which are all linear constraints; therefore, once discretized, each constraint is defined by a linear system. We first denote the number of elements as $N_\mathrm{e}$, the number of nodes as $N_\mathrm{n}$, and the number of nodes on the traction-free boundaries as $N_\mathrm{t}$. Note that $N_{\mathrm{dof}} = 3N_\mathrm{n}$ in our setting.

\paragraph{Divergence matrix}
The discrete form of the constraint in Equation~\eqref{eq:stress_conditions_div_constraint} is $D\sigma = 0$ where $D \in \mathbb{R}^{2 N_\mathrm{e} \times 3N_\mathrm{n}}$ is the discrete divergence operator, which is the globally assembled version of the element divergence matrix $D_\mathrm{elem} \in \mathbb{R}^{2 \times 12}$. For a bilinear quadrilateral element, it is defined as
\begin{equation}
    D_\mathrm{elem} \coloneqq \begin{bmatrix} 
    \frac{\partial \varphi_1}{\partial x_1} & 0 & \frac{\partial \varphi_1}{\partial x_2} &
    \frac{\partial \varphi_2}{\partial x_1} & 0 & \frac{\partial \varphi_2}{\partial x_2} &
    \frac{\partial \varphi_3}{\partial x_1} & 0 & \frac{\partial \varphi_3}{\partial x_2} &
    \frac{\partial \varphi_4}{\partial x_1} & 0 & \frac{\partial \varphi_4}{\partial x_2} \\
    0 & \frac{\partial \varphi_1}{\partial x_2} & \frac{\partial \varphi_1}{\partial x_1} &
    0 & \frac{\partial \varphi_2}{\partial x_2} & \frac{\partial \varphi_2}{\partial x_1} &
    0 & \frac{\partial \varphi_3}{\partial x_2} & \frac{\partial \varphi_3}{\partial x_1} &
    0 & \frac{\partial \varphi_4}{\partial x_2} & \frac{\partial \varphi_4}{\partial x_1} \\
    \end{bmatrix},
\end{equation}
where each basis function gradient is evaluated at the center of the element.

\paragraph{Traction-free matrix}
The traction-free constraint in Equation~\eqref{eq:stress_conditions_traction_free_constraint} can be written as $C\sigma = 0$ where $C \in \mathbb{R}^{2 N_\mathrm{t} \times 3N_\mathrm{n}}$ computes the net nodal force from all traction-free boundary degrees of freedom. The matrix $C$ is defined as the globally assembled version of the nodal constraint matrix $C_\mathrm{node}$:
\begin{equation}
    C_\mathrm{node} \coloneqq \begin{bmatrix}
        n_1 & 0 & n_2 \\
        0 & n_2 & n_1
    \end{bmatrix},
\end{equation}
where $n$ is the normal vector on the boundary of the given node. When a node is shared by multiple parent elements, the normal is taken as the average of the face normals of the parent elements. A special case occurs when the node is at a vertex of the geometry, in which case the stress tensor is set to be identically zero. 

\paragraph{Net force matrix}

The remaining constraints in Equations~\eqref{eq:stress_conditions_force_constraint}--\eqref{eq:stress_conditions_moment_constraint} can be written as $C_F \sigma = c_F$ where $C_F \in \mathbb{R}^{4 \times 3N_\mathrm{n}}$ computes the net load on the top and bottom boundaries, the net shear, and the net moment. The matrix $C_F$ is the globally assembled version, over the top and bottom degrees of freedom, of the nodal constraint matrix $C^F_\mathrm{node}$, which is defined as
\begin{equation}\label{eq:force_constraint_matrix}
    C^F_\mathrm{node} = \begin{bmatrix}
      0    & I_\mathrm{t}(x)    & 0   \\
      0    & I_\mathrm{b}(x) & 0    \\
      0    & 0        & 1    \\
      0    & x_1     & -x_2  \\
    \end{bmatrix}, \quad c_F = \begin{bmatrix}
      F \\ -F \\ 0 \\ 0
    \end{bmatrix},
\end{equation}
where 
\begin{equation}
    I_\mathrm{t}(x) = \begin{cases}
        1 & \text{if } x\in\partial_\mathrm{t}\Omega \\
        0 & \text{else}
    \end{cases}, \quad I_\mathrm{b}(x) = \begin{cases}
        1 & \text{if } x\in\partial_\mathrm{b}\Omega \\
        0 & \text{else}
    \end{cases}.
\end{equation}

\paragraph{Block constraints}
The single block constraint is then $\hat C \sigma = \hat f$ where $\hat C \in \mathbb{R}^{(2N_\mathrm{e} + 2N_\mathrm{t} + 4) \times 3N_\mathrm{n}}$ and $\hat f \in \mathbb{R}^{2N_\mathrm{e} + 2N_\mathrm{t} + 4}$ are defined as
\begin{equation} 
    \hat C \coloneqq \begin{bmatrix} C^\top_F & C^\top & D^\top\end{bmatrix}^\top, \quad \hat f \coloneqq \begin{bmatrix} c^\top_F & 0 & 0 \end{bmatrix}^\top.
\end{equation}
The reduced problem with a single linear block constraint is then:
\begin{equation} \label{eq:optim}
\begin{aligned}
\min_{\sigma} \quad & \mathcal O(\sigma), \\
\textrm{s.t.} \quad & \hat C\sigma = \hat f.
\end{aligned}
\end{equation}

\section{Synthetic data generation}\label{app:synthetic}

We consider small-strain plasticity governed by a rate-dependent J2 plasticity constitutive model with isotropic power-law hardening, following the formulation in \cite{ortiz1999variational}. Consider a body governed by an elastoplastic material occupying the region $\Omega \subset \mathbb{R}^d$ in the natural reference configuration over time $[0,T]$. The body has the following incremental energy,
\begin{equation}
\mathcal{E}(u,q,\epsilon^\mathrm{p}) = \int_\Omega \left[ \frac{1}{2} \epsilon^\mathrm{e} \cdot \mathbb{C} \epsilon^\mathrm{e} + W^\mathrm{p}(q) + \int_0^t  \phi(\dot{q}) \, \mathrm{d}t \right] \, \mathrm{d}\Omega,
\end{equation}
where $u \colon \Omega \times [0,T] \to {\mathbb R}^d$ is the displacement field and $\mathbb{C}$ is the elastic stiffness. Also, $\epsilon,\epsilon^\mathrm{e}, \epsilon^\mathrm{p} \colon \Omega \times [0,T] \to {\mathbb R}^{d\times d} $ are the total, elastic, and plastic strain, respectively. Note $\epsilon^\mathrm{e} = \epsilon - \epsilon^\mathrm{p}$, with $\epsilon = \text{sym}(\nabla u)$. Lastly, $q \colon \Omega \times [0,T] \to {\mathbb R_+}$ is the accumulated plastic strain, where $\dot{q} = \sqrt{\frac{2}{3}\dot{\epsilon}^\mathrm{p} \cdot \dot{\epsilon}^\mathrm{p}}$.\\

The plastic potential with power-law hardening and the dissipation potential for rate-sensitivity take the following forms:
\begin{equation}
    W^\mathrm{p}(q) = \sigma_y \left[ q + \frac{n\epsilon_0^\mathrm{p}}{n+1} \left(\frac{q}{\epsilon_0^\mathrm{p}}\right)^{(n+1)/n} \right],
\end{equation}
and
\begin{equation}
    \phi(\dot{q}) = \begin{cases} 
        \frac{m\sigma_y \dot{\epsilon}_0^\mathrm{p}}{m+1} \left( \frac{\dot{q}}{\dot{\epsilon}_0^\mathrm{p}}\right)^{(m+1)/m}, & \dot{q} \geq 0, \\ 
        \infty, & \dot{q} < 0.
    \end{cases}
\end{equation}
Note that $\epsilon_0^\mathrm{p},\dot{\epsilon}_0^\mathrm{p}$ are the reference plastic strain and strain rate, respectively, $n$ is the hardening exponent, $m$ is the rate-sensitivity exponent, and $\sigma_y$ is the reference yield stress. These five constitutive parameters are material-specific.

We describe the forward problem for this elastoplastic material. To obtain dynamic evolution, we consider stationarity of the incremental action integral,
\begin{equation}
    \mathcal{A}(u, q, \epsilon^\mathrm{p}) = \int_{t_1}^{t_2} 
    \Biggl( \mathcal{E}(u,q,\epsilon^\mathrm{p}) - \int_\Omega \frac{1}{2}\rho \dot{u}^2 \,\mathrm{d}\Omega - \int_{\partial\Omega} \bar t \cdot u \, \mathrm{d}S\Biggr) \,\mathrm{d}t,
\end{equation}
and thus we obtain the elastodynamic equation, the yield condition, and the plastic flow rule governing the evolution
\begin{align} 
0 &= \int_\Omega (-\mathbb{C} \epsilon^\mathrm{e} \cdot \nabla \varphi + f \cdot \varphi) \, \mathrm{d}\Omega +  \int_{\partial\Omega} \bar t \cdot \varphi \, \mathrm{d}S  \quad & \forall \varphi \in \mathcal{U}, \label{eq:plasticityQS1}  \\[2.5pt] 
0 &\in \sigma_M - \frac{\partial W^\mathrm{p}}{\partial q} - \partial \phi(\dot{q})    \quad & \text{on} \, \Omega,  \label{eq:plasticityQS2} \\[2.5pt] 
\dot{\epsilon}^\mathrm{p} &= \dot{q} M  \quad & \text{on} \, \Omega, \label{eq:plasticityQS3}
\end{align}
where $\mathcal{U} \coloneqq \{u \in W^{1,2}(\Omega), \, u = 0 \text{ on }\partial_u \Omega\}$ is the space of admissible displacement variations. The von Mises stress in Equation~\eqref{eq:plasticityQS2} is defined as $\sigma_M = \left(\frac{3}{2}\sigma_\mathrm{dev} \cdot \sigma_\mathrm{dev} \right)^{1/2} $, where $\sigma_\mathrm{dev} = (\mathbb{C} \epsilon^\mathrm{e}) - (1/d)\operatorname{tr}(\mathbb{C} \epsilon^\mathrm{e})I$ is the deviatoric stress. The elastic domain is 
\begin{equation}
    K = \{ \sigma \in \mathbb{R}^6 \text{  s.t.  } \sigma_M \leq \sigma_y \}, 
\end{equation}
and the incremental update on plastic strain is normal to the yield surface, in the flow direction $M = \frac{3}{2}\sigma_{\mathrm{dev}} / \sigma_M$. \\

\noindent We discretize the displacement, $u$, in space using standard Lagrange polynomial basis functions of degree 1. The plastic variables $\epsilon^\mathrm{p},q$ are discretized at the quadrature points. We use explicit central differences to update the displacement according to Equation~\eqref{eq:plasticityQS1} and ensure the timestep is sufficiently small to satisfy the Courant--Friedrichs--Lewy~(CFL) condition. We use an implicit backward Euler scheme for the plastic updates. We first predict stress with an elastic predictor. Then, we check for the yield criterion in Equation~\eqref{eq:plasticityQS2}. Within the elastic domain, $\dot{q} = 0$. Outside the elastic domain, we calculate $q$ with an implicit backward Euler scheme (solved via Newton--Raphson iterations). The flow rule in Equation~\eqref{eq:plasticityQS3} is then used to obtain the plastic corrector of the stress. \\

\bibliographystyle{abbrv}
\bibliography{ref.bib}

\end{document}